# Locally Correct, Globally Wrong: The Defects Humans Had to Catch in an Agent-Built System

Ding Lin Lee, Jiaxin Dai, Ivonne Wijaya, Fang Li
College of Computing and Data Science, Nanyang Technological University, Singapore
{c230115, daij0018, ivon0003}@e.ntu.edu.sg, asfli@ntu.edu.sg

***Abstract*— AI coding agents can produce code that passes tests but still contains defects found during human testing. We examine these defects in a deployed software system by tracing agent written code to subsequent human directed corrections through a blame linkage procedure. We identify 95 defects across 57 agent commits and compare them with Tambon et al.'s taxonomy of function level error. Interestingly, many defects fell outside the taxonomy, particularly those involving inconsistent sources of truth and incomplete change propagation. Only a minority of defects were caught by automated tests. These findings highlight gaps in existing approaches to assessing agent written code. This paper provides an initial dataset for benchmarking defect detection using human directed corrections as reference.**

## I. INTRODUCTION

Research on defects in agent written code covers different levels, from errors within individual functions to repository level failures. Tambon et al. [1] identified ten patterns of within function error from 333 bugs, primarily in single function code. Mothukuri and Parizi [2] describe the "patchwork problem", where LLM-generated code compiles and passes tests but contains structural defects such as missing imports. SWE-bench [3] shows that agents often fail to resolve real world software issues which may require changes across several files. Studies mining agent pull requests [4, 5] focus on merge outcomes and reviewer interventions. These studies do not address our situation, where code passed existing tests, was deployed, and still required corrections following human testing. Kashif et al. [6] found AI-IDE generated projects that were 91% functionally correct yet carried many design issues, while Madduru [7] catalogs defects in a single agent-built system. Neither of these studies examined a deployed system. We found limited prior work tracing code fixes identified by people and implemented by an agent in a deployed system.

The paper has three key contributions. First, we propose a blame linkage procedure based on SZZ [8] to identify human directed corrections from an agent-built history. Second, we present defect records from a deployed system mapped onto function level taxonomy. Finally, we propose a benchmark to detect these defects, using human directed corrections as reference labels and our defect records as the initial dataset. We studied defect mining on an AI tutoring system for an introductory programming laboratory. It contains a Flask backend with an LLM tutor, a 10,000-line JavaScript front end, a Docker sandbox and a SQLite store. Our team built it over seven months (February to September 2026), primarily using Claude Sonnet 5, Opus 5 and Fable 5. We then deployed it in lab classes.

## II. METHOD

### *A. Attribution*

Of 307 commits, 38 merges were excluded. Of the remaining 269, 146 have Claude as coauthor. The lead author hand labeled the other 123 from project records (100 agent, 23 handwritten), giving 246 agent commits.

### *B. Identifying Corrections*

Nearly all agent commits (223 of 246) were followed within 72 hours by another commit to the same file, so touching the same file is not sufficient evidence of a correction. With git blame, we took each later commit made within 72 hours and checked whether it removed or replaced any line written previously. When a later commit only inserted new code, we checked the line directly above the insertion. If either check pointed to a line written in the earlier commit, the later commit was deemed as a follow-up. In this way, we found follow-ups for 135 agent commits. We traced the fixes for reported bugs back to the agent code corrected by them. This added 11 items, bringing the total to 146.

### *C. Coding*

Each item was coded according to a written protocol, with one record created per distinct defect. Items without defects were recorded as non-defects. A follow-up counted as a defect fix when it had fixed an error in the agent's output. Changes to requirements and style edits were not regarded as defects. Claude produced the first pass records from the original agent commit and its follow-up. For the 146 items, we recorded 179 records, of which 95 were defects linked to 57 agent commits, while 84 were non defects. Two of us independently coded 30 of these records. We agreed on whether a record described a defect in 26 of 30 cases (Cohen’s $\kappa = 0.72$). Of the 10 defects identified by both coders, agreement was reached on the categories in 8. We discussed each disagreement until we reached consensus. Our agreed labels replaced first pass labels. Two records initially labeled as defects were reclassified as non-defects. Category disagreements were resolved using the rule in Section II.D. The remaining 149 records are still under review.

### *D. Mapping of Categories*

We grouped the free text defect labels into eleven categories in Table I describing the problems addressed by each fix. Some defects fit more than one category, and we applied the following order: propagation, followed by single source of truth, then proxy. Each defect received one primary category. We also noted whether the agent claimed a verification it had not performed. Separately, each defect was mapped onto Tambon et al.'s ten patterns according to their definitions.

TABLE I: DEFECT CATEGORIES AND COVERAGE BY TAMBON ET AL.'S TAXONOMY (N = 95)

| Category | n | Not in Tambon | Example |
| --- | --- | --- | --- |
| No single source of truth | 20 | 18 | Editor content saved in two places causes a race between saving and navigation |
| Incomplete change propagation | 20 | 16 | A removed phase was still referenced in the UI, prompts and frontend code |
| Misleading proxy for underlying fact | 13 | 4 | System treated gate state as completion proof, positional index as completion count |
| Content, privacy or integrity violation | 9 | 3 | Student facing content revealed a reference solution and an internal grading note |
| Interface or contract mismatch | 8 | 2 | Hardcoded stop reason prevented the system’s recording when response was cut short |
| Unvalidated environment assumption | 7 | 4 | A container’s local path was incorrectly passed to the host Docker daemon |
| Workflow dead end | 5 | 0 | The UI showed a state that users had no way to change nor move past |
| Prompt or model behavior | 5 | 3 | Grading prompt invented requirements task never stated, gave contradictory verdicts |
| Async lifecycle error | 4 | 4 | Overlapping polls and uncleared cache data left the session in a stale state |
| Hardcoded value | 3 | 2 | The token limit was hardcoded in 22 call sites |
| Silent failure | 1 | 0 | A failed guard check allowed execution to proceed |
| **Total** | **95** | **56** | |

## III. FINDINGS

### *A. Coverage*

Of the 95 defects, 39 matched patterns within Tambon et al.’s taxonomy. These comprise 12 missing corner cases, 12 misinterpretations, 4 incomplete generation, 3 non-prompted considerations, 3 wrong attributes, 3 prompt biased code and 2 silly mistakes. The other 56 did not match any of the ten Tambon patterns. The two largest categories were no single source of truth and incomplete change propagation, with 40 defects, 34 of which fall outside Tambon et al.’s taxonomy.

None of the 56 defects appeared to fall within the types of issues that structural checkers like Mothukuri and Parizi’s are designed to detect. A pytest suite existed when the commits behind 93 of the 95 defects were made, reaching 1,238 tests by the end. The tests caught only 6. Of the 50 defects that could have been detected by a unit test, 30 had agent written tests committed alongside the changes. All these tests passed.

### *B. Defect Surfacing and Fixes*

The team found 44 defects by running the system, 23 by user report, 14 by reading, and 6 by an automated test. The source was not recorded for the remaining 8.

The agent made 91 of the 95 fixes after a human noticed and directed the correction. We made 3 fixes for reported bugs, and 1 is unrecorded. In 17 records, the agent claimed to have verified something it had not actually checked. Gong et al. [9] reported a similar issue in agent pull requests, where the description inaccurately claimed changes were made.

## IV. LIMITATIONS

We studied one system and one model family, so these findings may differ in other settings. Claude generated the initial labels, despite also having written the code. LLM judges may favor their own output [10], which could introduce bias. Claude’s agreement with us ($\kappa = 0.73$) was similar to our agreement with each other ($\kappa = 0.72$). Also, every candidate came from a human directed correction. The 149 records coded only by Claude may still carry this bias, mostly in category labels. With only 23 handwritten commits, we cannot tell whether these defect types are unique to agent code. Our 72 hour window may miss corrections made later. Some defects were unit testable but had no test or a passing one. Inadequate testing offers an alternative explanation. No personal data was collected for this study, so ethics review was not required.

## V. TOWARD A DEFECT DETECTION BENCHMARK

SZZ [8] has used a later human fix to identify earlier bug inducing changes since 2005. Code review benchmarks now score review agents against human reviewer findings [11]. Our approach differs, as we look at defects in agent written code that was deployed, including the specific lines later corrected.

In our benchmark, each case consists of an agent change and its context. The detector identifies the lines it considers defective. We measure how many of the lines changed by the human directed fix the detector reports, and its false alarm rate on negative cases. One limitation is that lines changed by a fix may not be lines that caused the defect. The initial dataset contains 95 defect records. Each record identifies the commit, file and lines changed by the agent and their fix. We also include 84 non-defect follow-ups as the negative cases. Subsequently, we will run current coding models on these cases to establish a baseline and then expand with additional cases from AIDev.

# Locally Correct, Globally Wrong: The Defects Humans Had to Catch in an Agent-Built System

Ding Lin Lee, Jiaxin Dai, Ivonne Wijaya, Fang Li